\documentclass[lettersize,journal]{IEEEtran}

\usepackage[nocompress]{cite}
\usepackage[hidelinks,colorlinks,allcolors=blue]{hyperref}

\usepackage{amsmath,amssymb,amsfonts}
\usepackage{graphicx}
\usepackage{xcolor}
\usepackage[caption=false,font=footnotesize]{subfig}
\usepackage{textcomp}

\usepackage{balance}

\newtheorem{proposition}{Proposition}

\newtheorem{remark}{Remark}

\newcommand{\red}[1]{\textcolor[rgb]{0,0,0}{#1}}

\newcounter{MYtempeqncnt}
\begin{document}

    \title{\Large Performance Analysis of Differential Space-Time Line Code}

    \author{Ki-Hun Lee,~\IEEEmembership{Member,~IEEE}, Jingon Joung,~\IEEEmembership{Senior Member,~IEEE}, and Hamid Jafarkhani,~\IEEEmembership{Fellow, IEEE}%
        \vspace{-20px}
        \thanks{This work was supported in part by a Korea University Grant, in part by the National Research Foundation of Korea (NRF) grant funded by the Ministry of Science and Information and Communication Technology (MSIT) under Grant RS-2024-00405510, and in part by the Basic Science Research Program through the NRF funded by the Ministry of Education under Grant RS-2025-25397301. \textit{(Corresponding author: Jingon Joung}.)\\
        \indent Ki-Hun Lee is with the Department of Electronics and Information Engineering, Korea University, Sejong 30019, South Korea (e-mail: kihunlee@korea.ac.kr).\\
        \indent Jingon Joung is with the School of Electrical and Electronics Engineering, Chung-Ang University, Seoul 06974, South Korea (e-mail: jgjoung@cau.ac.kr).\\
        \indent Hamid Jafarkhani is with the Department of Electrical Engineering and Computer Science, University of California, Irvine, Irvine, CA 92697 USA (e-mail: hamidj@uci.edu).}
    }

    \markboth{IEEE Transactions on Vehicular Technology,~Vol.~00, No.~00, Month~2026}%
    {K.-H. Lee \MakeLowercase{\textit{et al.}}: Performance Analysis of Differential Space-Time Line Code}

    \maketitle

    \begin{abstract}
        \looseness=-1 We analytically characterize the bit error rate (BER) performance of $M$-ary phase-shift keying ($M$-PSK) differential space-time line code (Diff-STLC). We first show that the bounded maximum-likelihood (ML) receiver preserves \red{the decision regions of the conventional joint ML (JML) detector} for PSK modulation almost surely, which explains why the two detectors achieve the same BER performance. Based on this decision-region equivalence, we derive a BER union bound by expressing each conditional pairwise error probability (PEP) as an indefinite Hermitian quadratic-form tail probability of the four-slot received vector, which retains the Gauss--Markov covariance across the previous and current blocks. An approximate BER expression also provides analytical insights into quasi-static high-SNR coding-gain comparisons of Diff-STLC with differential space-time block code (Diff-STBC) and coherent space-time codes.
    \end{abstract}

    \vspace{-7px}

    \section{Introduction}
    \IEEEPARstart{D}{ifferential} communication schemes have been widely investigated in multiple-input multiple-output (MIMO) systems, as they do not require explicit channel state information (CSI) and are well suited to time-varying environments, such as mobile and vehicular communications \red{(see \cite{Ja01} and the references therein)}. These properties are particularly useful in scenarios with high CSI-acquisition overhead or rapid channel variation. \red{Designing transmission techniques for such high-mobility scenarios continues to be an important research direction. For example, cyclic delay diversity was recently applied to affine frequency division multiplexing with index modulation over linear time-varying channels \cite{JSAC2025_CDDAFDMIM}.}

    The coherent space-time line code (STLC) was introduced in \cite{ACCESS2018_STLC} as a symmetric counterpart of the space-time block code (STBC) \cite{JSAC1998_Alamouti} \red{(STLC is also known as a dual Alamouti code in an earlier study in \cite{LiJa11})}. Differential STLC (Diff-STLC) was then proposed in \cite{TVT2024_DiffSTLC} by applying this symmetry to differential STBC (Diff-STBC) \cite{GLOCOM2001_DiffSTBC}, enabling differential operation without requiring explicit CSI at either the transmitter or the receiver while retaining diversity gain. Numerical results in \cite{TVT2024_DiffSTLC} demonstrated that Diff-STLC outperforms Diff-STBC and approaches coherent STLC, while \cite{TVT2025_LowComplexityDiffSTLC} subsequently proposed a low-complexity bounded maximum-likelihood (ML) receiver that achieves the same bit error rate (BER) as the joint ML (JML) detector. \red{More recently, differential space-time transmission has been applied to cell-free MIMO \cite{Freitas2026_CellFreeDSTBC} and reconfigurable intelligent surfaces \cite{Qiu2026_RISDSTM}, unified transceivers have been developed for Diff-STBC and Diff-STLC \cite{TVT2025_ReconfigurableDiffSTBCDiffSTLC}, and Diff-STLC has been extended to orthogonal frequency-division multiplexing with resource-grid mapping for time-varying frequency-selective channels \cite{ChLeAdLeJo26}.}

    \red{Following the introduction of differential and unitary space-time modulation, several studies have analyzed the error performance of differential space-time codes. An approximate BER expression in the high signal-to-noise ratio (SNR) regime was developed for quasi-static fading in \cite{Gao2003_BERDiffSTBC}. Under temporally correlated block fading, the pairwise error probability (PEP) for unitary codes was derived in \cite{Chiavaccini2003_FurtherDiffSTM}, while the BER for Diff-STBC was obtained in closed form in \cite{Soh2005_DiffOSTBCBEP}. A BER for orthogonal codes and a PEP for cyclic codes were derived under non-identical block fading in \cite{Tao2009_NonIdenticalDUSTM}. A unified framework for performance analysis of differential detection over block fading was presented in \cite{Pauli2008_UnifiedDifferentialAnalysis}, and a PEP expression and the corresponding pairwise error floor were derived for blockwise time-varying channels in \cite{Nguyen2012_DSTMPerformance}. More recently, a PEP-based BER union bound was derived for an STBC-based differential spatial-modulation scheme assuming correct decision feedback and a channel constant over two consecutive blocks \cite{Wei2026_STBCDSMPermutations}. However, these results do not directly characterize the Diff-STLC detection metric and its dependence on the differential transmit state under symbol-wise fading.} Moreover, the diversity analysis in \cite{TIFS2026_DiffSTLCHopping} relies on a high-correlation approximation and therefore does not characterize the Doppler-induced error floor, motivating a new analytical framework that preserves the four-slot statistical dependence.

    This paper extends recent studies on Diff-STLC \cite{TVT2024_DiffSTLC, TVT2025_LowComplexityDiffSTLC} by providing an analytical foundation for the numerical results previously observed. We first prove that the bounded ML receiver of \cite{TVT2025_LowComplexityDiffSTLC} yields the same hard decisions as the JML detector for $M$-PSK modulation, so that their BER equivalence follows from the detector structure rather than being merely a simulation observation. Using the resulting decision-region separability, we derive a BER union bound. Each conditional PEP is represented as an indefinite Hermitian quadratic-form (QF) tail probability of the four-slot received vector. This representation retains channel variation, receiver noise, and their correlation across the previous and current blocks. We also derive an approximate BER expression and use it to quantify the quasi-static high-SNR coding-gain advantage of Diff-STLC over reciprocal Diff-STBC and its performance relative to coherent STBC/STLC.

    \IEEEpubidadjcol

    \section{Diff-STLC System Model}\label{sec:sysModel}
    We consider a $1\!\times\!K$ $M$-PSK Diff-STLC system with one transmit antenna and $K$ receive antennas, as in \cite{TVT2024_DiffSTLC,TVT2025_LowComplexityDiffSTLC}. A packet contains $N$ pairs of information symbols, each encoded into two Diff-STLC symbols, yielding $2N$ symbol transmissions. We assume that the wireless channel vector at the $m$th symbol transmission, $\mathbf h[m]\in\mathbb C^{K\times1}$, $m\in\{1,2,\dots,2N\}$, follows the first-order Gauss--Markov model $\mathbf h[m]=\gamma\mathbf h[m-1]+\mathbf w[m]$, with $\mathbf h[1]\sim\mathcal{CN}(\mathbf 0,\mathbf I_K)$, $\mathbf w[m]\sim\mathcal{CN}(\mathbf 0,(1-\gamma^2)\mathbf I_K)$, and $\gamma=J_0(2\pi f_dT_s)$, where $\mathbf{0}$, $\mathbf{I}_K$, $J_0(\cdot)$, and $f_dT_s$ denote the all-zero vector, a $K\times K$ identity matrix, a zeroth-order Bessel function of the first kind, and normalized Doppler frequency, respectively \cite{TVT2024_DiffSTLC}.\footnote{\red{The first-order Gauss--Markov model matches the Jakes correlation at one symbol interval but differs over longer intervals, which affects the BER at $f_dT_s \gtrsim 0.003$; Jakes channels can be analyzed accurately via Remark 2.}} The noise matrix $\mathbf Z[n]\in\mathbb C^{K\times2}$ has independent and identically distributed $\mathcal{CN}(0,\sigma_z^2)$ entries, and the transmit SNR is defined as $\rho=1/\sigma_z^2$. Let $\mathbf x[n]=[x_1[n]~x_2[n]]^{\rm T}$, $n\in\{1,2,\dots,N\}$, denote the $n$th pair of unit-modulus $M$-PSK symbols, and let $\bar{\mathbf s}[n]=[\bar s_1[n]~\bar s_2[n]]$ denote the normalized Diff-STLC signals. Following \cite[(2)--(3)]{TVT2025_LowComplexityDiffSTLC}, $\bar{\mathbf s}[0]=[1,1]$ and the encoder is equivalently expressed as $\bar{\mathbf s}[n]=\bar{\mathbf s}[n-1]\mathbf C(\mathbf x[n])$, where
    \begin{equation}
        \mathbf C(\mathbf x)=\tfrac{1}{\sqrt2}
        \left[\begin{smallmatrix}
            x_1^* & -x_2\\
            x_2^* & x_1
        \end{smallmatrix}\right],\qquad \mathbf C(\mathbf x)\mathbf C^{\rm H}(\mathbf x)=\mathbf I_2.
        \label{eq:Cx}
    \end{equation}
    Hence, $\|\bar{\mathbf s}[n]\|^2=2$, and $\bar{\mathbf s}[n]$ represents the normalized two-slot transmit state generated by the differential encoder. Using $\bar{\mathbf s}[n]$, the $k$th row $\mathbf r_k[n]$ of the received signal matrix $\mathbf R[n]$ in \cite[(4)]{TVT2025_LowComplexityDiffSTLC} is given by
    \begin{equation}
        \mathbf r_k[n]
        \!=\!
        \begin{bmatrix}
            h_k[2n\!-\!1]\bar s_1[n] & h_k[2n]\bar s_2[n]
        \end{bmatrix}
        +\mathbf z_k[n],
        \label{eq:physical-row}
    \end{equation}
    where $\mathbf z_k[n]$ is the $k$th row of $\mathbf Z[n]$.

    The high-correlation approximation in \cite{TVT2024_DiffSTLC} motivates the differential recursion $\mathbf R[n]\simeq\mathbf R[n-1]\mathbf C(\mathbf x[n])+\mathbf Z[n]-\mathbf Z[n-1]\mathbf C(\mathbf x[n])$. \red{The corresponding conventional JML detector exhaustively searches all symbol pairs and} is given by
    \begin{equation}
        \widehat{\mathbf x}[n]=\arg\!\min_{\mathbf x\in\mathcal X^2}\left\|\mathbf R[n]-\mathbf R[n-1]\mathbf C(\mathbf x)\right\|_F^2,
        \label{eq:diffstlc-ml}
    \end{equation}
    where $\mathcal X$ denotes the Gray-coded $M$-PSK symbol alphabet. \red{Note that \eqref{eq:diffstlc-ml} uses the metric derived under the high-correlation approximation, whereas ML detection under the Gauss--Markov channel model maximizes the likelihood of the two received blocks.}

    \subsection{Decision-Region Equivalence of Bounded ML and JML}
    The bounded ML receiver of \cite{TVT2025_LowComplexityDiffSTLC} decomposes the joint search into two single-symbol decisions and restricts each decision to three neighboring candidates around the relaxed rounded estimate. For a fixed two-symbol block, the computational complexity of detection is therefore reduced from $O(KM^2)$ to $O(K)$. The following proposition explains the observed BER equivalence between the bounded ML receiver and the \red{exhaustive} JML detector.

    \begin{proposition}\label{proposition1}
        For $M$-PSK modulation, the bounded ML receiver in \cite[(19)--(20)]{TVT2025_LowComplexityDiffSTLC} produces the same hard decision as the JML detector in \eqref{eq:diffstlc-ml}, except for zero-probability metric ties on decision boundaries under the continuous fading and noise model. Therefore, the two receivers induce identical BER.
    \end{proposition}
    \begin{IEEEproof}
        \looseness=-1 Let $\mathbf A=\mathbf R^{\rm H}[n-1]\mathbf R[n]=[a_{uv}]$. Up to candidate-independent terms, \eqref{eq:diffstlc-ml} is equivalent to maximizing $\operatorname{Re}\{\mathrm{tr}(\mathbf C^{\rm H}(\mathbf x)\mathbf A)\} =\operatorname{Re}\{x_1a_{11}+x_1^*a_{22}\}/\sqrt{2}+\operatorname{Re}\{x_2a_{21}-x_2^*a_{12}\}/\sqrt{2}$, and the two symbols $x_1$ and $x_2$ can be decoded separately. Define $\eta_1=a_{11}+a_{22}^*$ and $\eta_2=a_{21}-a_{12}^*$. The objective function for $x_q=e^{j2\pi m_q/M}$, $m_q\in\{0,\ldots,M\!-\!1\}$, is
        \begin{equation}
            f_q(m_q)=\tfrac{|\eta_q|}{\sqrt{2}}\cos\!\left(\tfrac{2\pi m_q}{M}+\angle\eta_q\right),\quad q\in\{1,2\}.
            \label{eq:cost-sinusoid}
        \end{equation}
        \looseness=-1 The relaxed maximizer is $\widetilde m_q^{\rm o}=\operatorname{Mod}(-(M/2\pi)\angle\eta_q,M)$, where $\operatorname{Mod}(u,M)=u-M\lfloor u/M\rfloor$. Let $\widehat m_q=\operatorname{Mod}(\operatorname{round}(\widetilde m_q^{\rm o}),M)$ and define the bounded-ML candidate set as $\mathcal M_q=\{\operatorname{Mod}(\widehat m_q-1,M),\widehat m_q,\operatorname{Mod}(\widehat m_q+1,M)\}$. Except for a metric tie when $\widetilde m_q^{\rm o}$ lies on a PSK decision boundary, $\widehat m_q$ is the unique discrete maximizer of \eqref{eq:cost-sinusoid}. Since $\widehat m_q\in\mathcal M_q$, maximizing $f_q(m_q)$ over $\mathcal M_q$ yields the same decision as maximizing it over $\{0,\ldots,M-1\}$ almost surely. Applying this result independently to $q=1$ and $q=2$ proves that the bounded ML receiver and JML induce the same BER.
    \end{IEEEproof}

    Proposition \ref{proposition1} establishes that the proposed analytical framework simultaneously characterizes the practical bounded ML receiver and the \red{exhaustive} JML detector without requiring separate performance analyses. Therefore, the BER analysis based on the JML metric in \eqref{eq:diffstlc-ml} applies equally to \red{both receivers and the symbol-wise implementation. Note that Proposition~\ref{proposition1} and the BER analysis are restricted to $M$-PSK modulation. For non-constant-modulus constellations, normalization of the general Diff-STLC encoder by $\|\mathbf x\|$ can cause detection ambiguity when one symbol pair is a positive multiple of another \cite[Remark~2]{TVT2024_DiffSTLC}}.

    \begin{remark}
        \red{Since $\widehat{m}_q$ is almost surely the unique discrete maximizer of \eqref{eq:cost-sinusoid}, the neighboring candidates in $\mathcal M_q$ never change the decision. Hence, the three-candidate search in \cite{TVT2025_LowComplexityDiffSTLC} can be replaced by a single rounding operation per symbol without BER loss.}
    \end{remark}

    \section{BER Analysis of Diff-STLC} \label{sec:analysis}
    We now derive an analytical BER framework for Diff-STLC. In the following analysis, $\bar{\mathbf{s}}$ denotes the previous transmit state defined in Section \ref{sec:sysModel}, and $\bar{\mathbf{s}}\mathbf C_a$ denotes the corresponding current transmit state when the differential matrix $\mathbf C_a$ is applied. Starting from the JML metric in \eqref{eq:diffstlc-ml}, whose decision regions coincide with those of the bounded ML receiver by Proposition \ref{proposition1}, each pairwise decision event is represented as an indefinite Hermitian QF tail probability while explicitly preserving the four-slot Gauss--Markov covariance that captures the temporal channel correlation across the differential detection interval. Averaging the resulting conditional PEPs over the stationary transmit-state distribution yields the BER union bound and the approximate BER expression.

   \subsection{Exact Conditional PEP}
    Let $\mathcal O_M$ denote the \red{closure of the} set of normalized transmit states $\bar{\mathbf{s}}$ reachable by the differential encoder under $M$-PSK signaling, and let $\mu_M$ be the stationary distribution induced by the random data sequence. When the set of reachable states is finite, averaging with respect to $\mu_M$ reduces to a finite weighted sum over the reachable states. For the transition to the data block $n\ge 1$, where $n=1$ corresponds to the detection using the initial reference block, we condition on the previous transmit state $\bar{\mathbf{s}}=[\bar{s}_1,\bar{s}_2]\in\mathcal O_M$ and on the true differential matrix $\mathbf C_a=\mathbf C(\mathbf x_a)$. For the $k$th receive antenna, let $r_{k,t}[n]$ denote the $t$th entry of $\mathbf r_k[n]$, $t\in\{1,2\}$. Stack the two previous and two current received samples as
    \begin{equation}
        \mathbf v_k=
        \begin{bmatrix}
            r_{k,1}[n-1] & r_{k,2}[n-1] & r_{k,1}[n] & r_{k,2}[n]
        \end{bmatrix}^{\rm T}.
        \label{eq:v-stack}
    \end{equation}
    The associated transmitted four-slot state is
    \begin{equation}
        \mathbf t_a=
        \begin{bmatrix}
            \bar{\mathbf{s}} & \bar{\mathbf{s}}\mathbf C_a
        \end{bmatrix}^{\rm T}.
        \label{eq:t-state}
    \end{equation}
    For notational compactness, define $\mathbf h_{4,k}$ as the four-slot channel vector associated with the transition from $\mathbf r_k[n-1]$ to $\mathbf r_k[n]$ in chronological order, and define $\mathbf z_{4,k}$ analogously. For $n\ge2$, $\mathbf h_{4,k}=[h_k[2n-3]~h_k[2n-2]~h_k[2n-1]~h_k[2n]]^{\rm T}$. For $n=1$, the first two entries correspond to the two initial-reference channel uses and the last two entries to the first data block. By stationarity, both cases have the same four-slot covariance. Then \eqref{eq:physical-row} gives $\mathbf v_k=\operatorname{diag}(\mathbf t_a)\mathbf h_{4,k}+\mathbf z_{4,k}$. Under the Gauss--Markov channel model, the four-slot channel correlation matrix of $\mathbf h_{4,k}$ is
    \begin{equation}
        [\mathbf R_h]_{i,j}=\gamma^{|i-j|},\qquad i,j=1,\ldots,4.
        \label{eq:Rh}
    \end{equation}
    Thus, $\mathbf v_k\sim\mathcal{CN}(\mathbf 0,\boldsymbol{\Sigma}_a)$ and
    \begin{equation}
        \boldsymbol{\Sigma}_a=(\mathbf t_a\mathbf t_a^{\rm H})\circ\mathbf R_h+\sigma_z^2\mathbf I_4,
        \label{eq:Sigma-a}
    \end{equation}
    where $\circ$ denotes the Hadamard product. Unlike conventional differential STBC analyses, the covariance matrix in \eqref{eq:Sigma-a} retains the mixed slot correlations $\gamma$, $\gamma^2$, and $\gamma^3$, together with the receiver noise, thus preserving the statistical coupling between the previous and current received blocks.

    \looseness=-1 To express the JML residual as a QF in $\mathbf v_k$, define $\mathbf L_c=[-\mathbf C_c^{\rm T} ~ \mathbf I_2]$ and $\mathbf B_c=\mathbf L_c^{\rm H}\mathbf L_c$ for any candidate matrix $\mathbf C_c$.
    With this notation, the candidate metric in the $k$th receive antenna is
    \begin{equation}
        d_{c,k}=\|\mathbf r_k[n]-\mathbf r_k[n-1]\mathbf C_c\|^2
        = \mathbf v_k^{\rm H}\mathbf B_c\mathbf v_k .
        \label{eq:db}
    \end{equation}
    Therefore, the pairwise error event in which the detector prefers the candidate $\mathbf C_b$ over the true differential matrix $\mathbf C_a$ is
    \begin{equation}
        Q_{a,b}
        =
        \sum\nolimits_{k=1}^{K}
        \mathbf v_k^{\rm H}(\mathbf B_b-\mathbf B_a)\mathbf v_k
        \le0,
        \label{eq:q-ab}
    \end{equation}
    which converts the pairwise decision event into an indefinite Hermitian QF, thereby enabling the use of established QF distribution theory for the exact conditional PEP evaluation.

    Let $\{\lambda_1,\lambda_2,\lambda_3,\lambda_4\}$ be the real-valued eigenvalues of $		\boldsymbol{\Sigma}_a^{1/2}(\mathbf B_b-\mathbf B_a)\boldsymbol{\Sigma}_a^{1/2}$.
    The characteristic function of $Q_{a,b}$ is
    \begin{equation}
        \phi_{a,b}(\omega)
        =
        \prod\nolimits_{i=1}^{4}(1-j\omega\lambda_i)^{-K}.
        \label{eq:cf}
    \end{equation}
    Equivalently, without explicitly forming the eigenvalues,
    \begin{equation}
        \phi_{a,b}(\omega)
        =
        \det\!\left[
        \mathbf I_4
        -j\omega(\mathbf B_b-\mathbf B_a)\boldsymbol{\Sigma}_a
        \right]^{-K}.
        \label{eq:cf-det}
    \end{equation}
    Thus, the number of receive antennas appears only through the $K$th power of a $4\times4$ determinant, while the channel correlation and SNR parameters enter through $\boldsymbol{\Sigma}_a$ in \eqref{eq:Sigma-a}. Using the Gil-Pelaez inversion formula \cite{GilPelaez1951}, \red{the exact conditional PEP for the detection metric in \eqref{eq:diffstlc-ml}} is obtained as
    \begin{equation}
        P_{a,b}(\bar{\mathbf{s}})
        =
        \Pr(Q_{a,b}\le0)
        =
        \frac12
        \!-\!
        \frac1\pi\!
        \int_0^\infty\!\!
        \operatorname{Im}\!\left\{\!
        \frac{\phi_{a,b}(\omega)}{\omega}
        \!\right\}d\omega .
        \label{eq:qf-pep}
    \end{equation}
    This PEP accounts for channel variation and the receiver-noise contributions from the previous and current received blocks.

    \begin{remark} \red{The QF analysis in \eqref{eq:Sigma-a}--\eqref{eq:qf-pep} also applies to a zero-mean stationary circularly symmetric complex Gaussian channel with $[\mathbf R_h]_{i,j}=r(i-j)$, where $r(\ell)=\mathbb E[h_k[m+\ell]h_k[m]^*]$ and $r(-\ell)=r(\ell)^*$. The BER depends on the full four-slot covariance, with $r(\ell)=J_0(2\pi f_dT_s\ell)$ for the Jakes model.}
    \end{remark}

    For numerical evaluation, the integral in \eqref{eq:qf-pep} can be computed directly by one-dimensional quadrature. For a positive integer $K$, the same QF distribution can also be evaluated by a standard finite-sum inversion of the characteristic function of indefinite Hermitian QFs \cite{Turin1960}. In Section \ref{sec:numerical}, this finite-sum evaluation is used for the inner conditional PEPs, whereas \eqref{eq:qf-pep} is retained as the compact analytical expression.

    \subsection{BER Union Bound}
    We now derive a BER union bound by averaging the conditional PEP \eqref{eq:qf-pep} over the stationary transmit-state distribution and using the decision-region separability established in Proposition~\ref{proposition1}. This separability allows the bit-error events of the two PSK symbols to be bounded separately while preserving the BER of the JML and bounded ML detectors. Index the two $M$-PSK symbols in a true pair by $a=(i,j)$, let $g(p)=p\oplus\lfloor p/2\rfloor$ denote the reflected Gray codeword associated with the phase index $p$, and let $d_{\rm H}(\cdot,\cdot)$ denote the Hamming distance between the Gray codewords. The bit-error event for $x_1$ is in the upper bound of the union of pairwise events $(i,j)\to(i',j)$, whereas that for $x_2$ is in the upper bound of the union of pairwise events $(i,j)\to(i,j')$. Averaging these conditional PEPs on $\mu_M$, the BER union bound is given by \eqref{eq:sep-bound-general} at the top of the next page.
    \begin{figure*}[!t]
        \normalsize
        \setcounter{MYtempeqncnt}{\value{equation}}
        \begin{equation}
            P_{\rm b}\le
            \frac{1}{2M^2\log_2M}
            \int_{\mathcal O_M}
            \sum_{i=0}^{M-1}\sum_{j=0}^{M-1}
            \Bigg[
            \sum_{\substack{i'=0\\i'\ne i}}^{M-1}
            d_{\rm H}(g(i),g(i'))P_{(i,j),(i',j)}(\bar{\mathbf{s}})
            +
            \sum_{\substack{j'=0\\j'\ne j}}^{M-1}
            d_{\rm H}(g(j),g(j'))P_{(i,j),(i,j')}(\bar{\mathbf{s}})
            \Bigg]d\mu_M(\bar{\mathbf{s}}).
            \label{eq:sep-bound-general}
            \vspace{-6px}
        \end{equation}
        \vspace{-5px}
        \setcounter{equation}{\value{MYtempeqncnt}}
        \hrulefill
    \end{figure*}
    \addtocounter{equation}{1}

    For a compact representation, group the wrong symbols by phase offset $\ell\in\{1,\ldots,M-1\}$. Define $d_{p,\ell}=d_{\rm H}(g(p),g(p+\ell))$ as the number of bit errors caused by an offset-$\ell$ symbol error from phase index $p$, and define its phase average as $\bar d_M(\ell)=\sum_{p=0}^{M-1}d_{p,\ell}/M$, where all index arithmetic is modulo $M$. The bound in \eqref{eq:sep-bound-general} can then be written as
    \begin{equation}
        P_{\rm b}\le\frac{1}{\log_2 M}\sum\nolimits_{\ell=1}^{M-1}\bar d_M(\ell)\bar P_\ell,
        \label{eq:compact-mpsk-bound}
    \end{equation}
    where $\bar P_\ell$ is the offset-$\ell$ conditional PEP averaged over the transmit states and normalized by the average Gray-code Hamming weight $\bar d_M(\ell)$, written as
    \begin{align}
        \label{eq:Pbarl-def}
        \bar P_\ell
        =\frac{1}{2M^2\bar d_M(\ell)}\!
        \int_{\mathcal O_M}
        \!\sum\nolimits_{i,j=0}^{M-1}&
        \big[d_{i,\ell}P_{(i,j),(i+\ell,j)}(\bar{\mathbf{s}})\\
        &+d_{j,\ell}P_{(i,j),(i,j+\ell)}(\bar{\mathbf{s}})\big]d\mu_M(\bar{\mathbf{s}})\nonumber.
    \end{align}
    Here, this average Gray-code Hamming weight is explicitly derived as
    \begin{equation}
        \bar d_M(\ell)=
        \sum\nolimits_{r=0}^{m-1}\frac{2}{L_r}
        \min\{\delta_r(\ell),L_r-\delta_r(\ell)\},
        \label{eq:gray-weight-closed}
    \end{equation}
    where $m=\log_2 M$, $\delta_r(\ell)=\operatorname{Mod}(\ell,L_r)$, $L_r=2^{r+2}$ for $r<m-1$, and $L_{m-1}=M$. Thus, \eqref{eq:compact-mpsk-bound} is a phase-offset regrouping of \eqref{eq:sep-bound-general} without any additional symmetry assumption.

    \subsection{Approximate BER}
    \begin{figure*}[!t]
        \normalsize
        \setcounter{MYtempeqncnt}{\value{equation}}
        \vspace{-5px}
        \begin{equation}
            P_{\rm b}^{\rm approx}
            \triangleq
            \frac{1}{2M^2\log_2M}
            \int_{\mathcal O_M}
            \sum_{i=0}^{M-1}\sum_{j=0}^{M-1}
            \Bigg[
            \sum_{i'\in\mathcal N(i)}
            P_{(i,j),(i',j)}(\bar{\mathbf{s}})
            +
            \sum_{j'\in\mathcal N(j)}
            P_{(i,j),(i,j')}(\bar{\mathbf{s}})
            \Bigg]d\mu_M(\bar{\mathbf{s}}),
            \label{eq:nn-approx}
            \vspace{-5px}
        \end{equation}
        \setcounter{equation}{\value{MYtempeqncnt}}
        \hrulefill
        \vspace{-10px}
    \end{figure*}
    \addtocounter{equation}{1}
    Motivated by the dominant error events of Gray-coded PSK constellations, an approximate BER expression is obtained by applying the same transmit-state averaging as in \eqref{eq:compact-mpsk-bound}, while retaining only the minimum-distance symbol alternatives. This yields \eqref{eq:nn-approx} at the top of the next page, where $\mathcal N(i)$ denotes the set of minimum-distance PSK neighbors of symbol $i$, each of which differs from it by one bit under Gray code. The approximation in \eqref{eq:nn-approx} is not a bound; it uses the same conditional PEPs $P_{a,b}(\bar{\mathbf s})$ as the BER union bound, while retaining only these dominant pairwise events.

    \red{Although the Diff-STLC encoder starts from the fixed initial state $\bar{\mathbf s}[0]=[1,1]$, \eqref{eq:compact-mpsk-bound} and \eqref{eq:nn-approx} characterize steady-state BER performance. For the considered differential encoder with independent and identically distributed information symbols, the expected packet-averaged error probability approaches its steady-state value as the packet length increases, reducing the contribution of the initialization transient.}

    \section{Numerical Validation} \label{sec:numerical}

    This section validates the BER union bound in \eqref{eq:compact-mpsk-bound} and the approximate BER expression in \eqref{eq:nn-approx} through Monte Carlo simulation over a wide range of modulation orders, receive-antenna configurations, and Doppler conditions. Specifically, validation is performed for $M\in\{4,8,16\}$ and $K\in\{2,4,8\}$ to examine the agreement between analysis and simulation on different PSK modulation orders and receive-antenna configurations. Monte Carlo results are obtained using the Gauss--Markov channel model in Section \ref{sec:sysModel} and the JML detector in \eqref{eq:diffstlc-ml}, with 1,200 bits per packet. By Proposition \ref{proposition1}, the same curves also apply to the bounded ML receiver. \red{Bit errors are counted from the first data block, whose detection uses the noisy initial reference.}

\begin{figure*}[!t]
        \vspace{-10px}
        \centering
        \subfloat[4-PSK ($M=4$)]{%
            \includegraphics[width=0.3\textwidth, height=.28\textwidth]{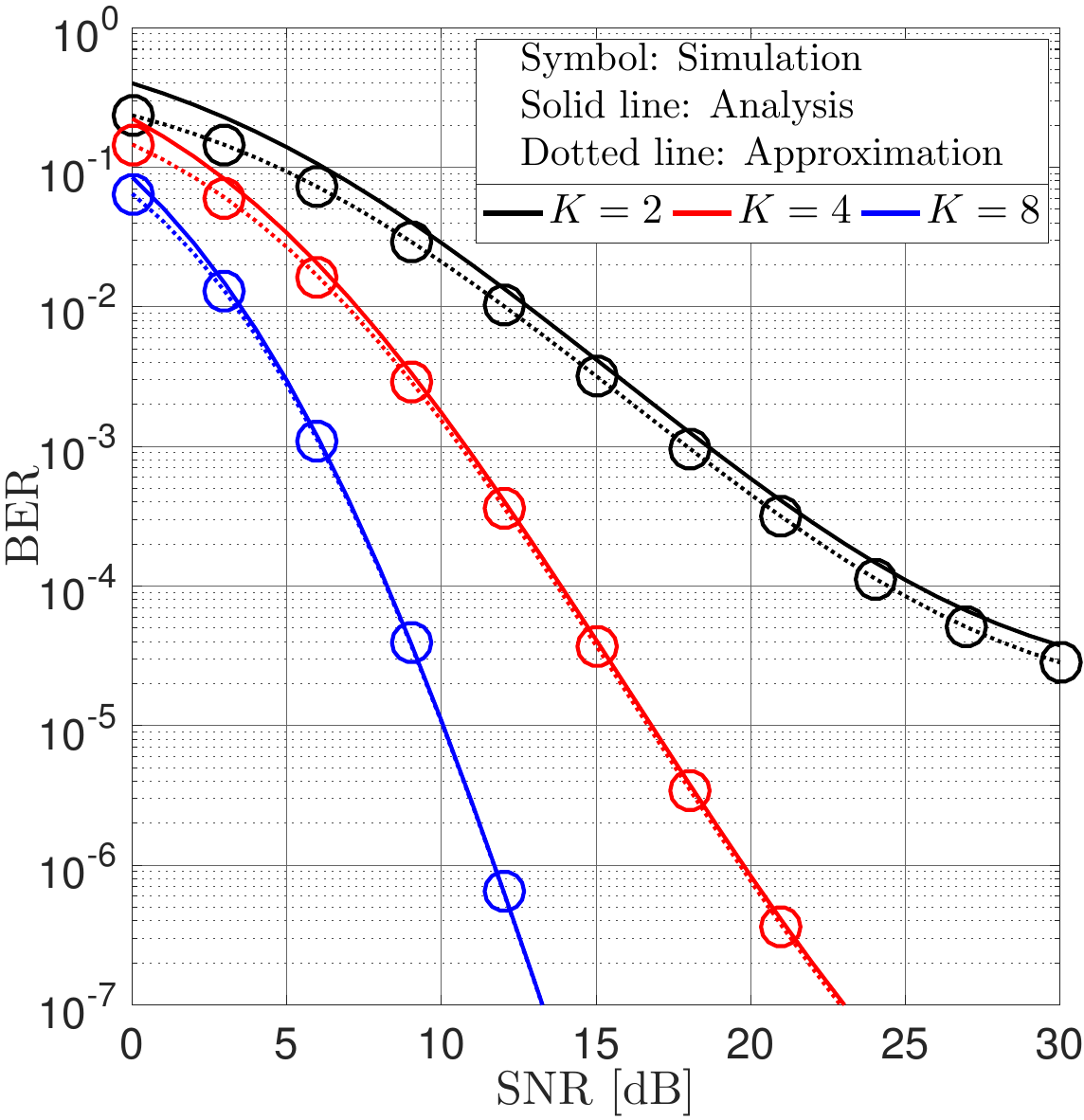}
            \label{fig:snr-m4}}
        \hfil
        \subfloat[8-PSK ($M=8$)]{%
            \includegraphics[width=0.3\textwidth, height=.28\textwidth]{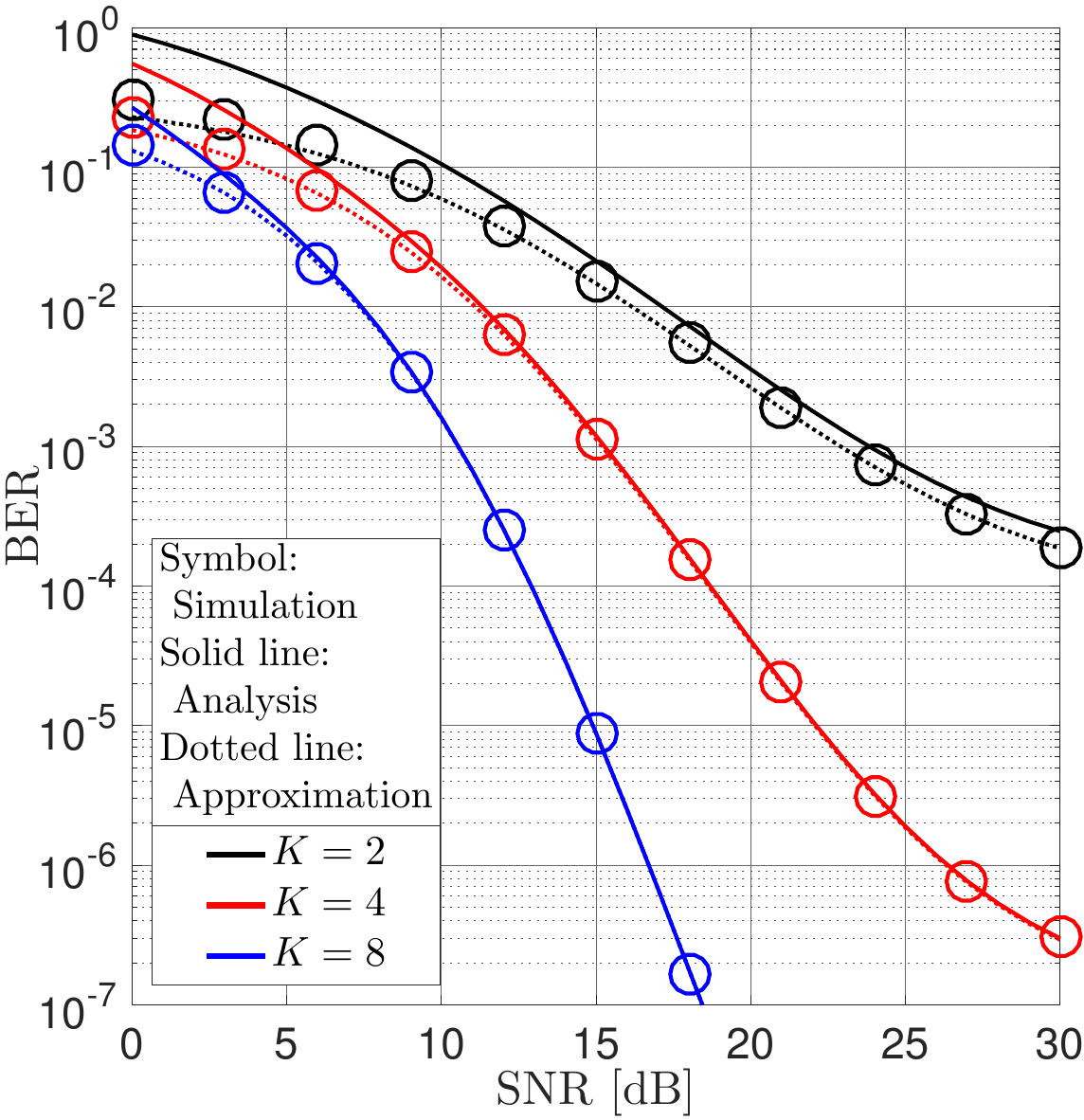}
            \label{fig:snr-m8}}
        \hfil
        \subfloat[16-PSK ($M=16$)]{%
            \includegraphics[width=0.3\textwidth, height=.28\textwidth]{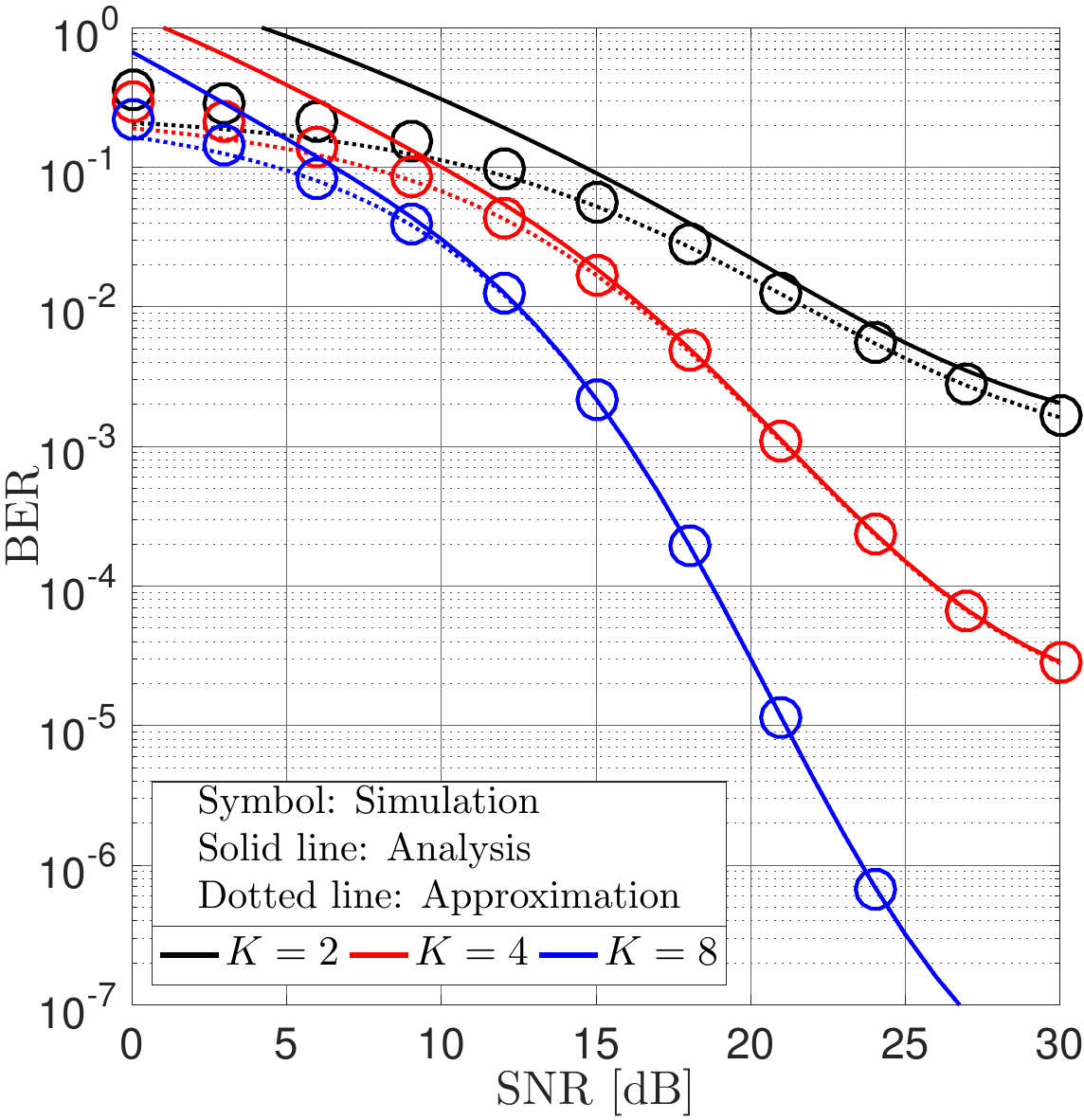}
            \label{fig:snr-m16}}
        \caption{\red{BER performance of Diff-STLC over transmit SNR for two fixed normalized Doppler frequencies $f_dT_s\in\{0.01,0.05\}$. The legend in (c) applies to all three panels.}}
        \label{fig:snr}
        \vspace{-10px}
    \end{figure*}

\begin{figure*}[!t]
        \centering
        \makebox[\textwidth][c]{%
            \begin{minipage}[t]{0.625\textwidth}
                \vspace{0pt}
                \centering
                \captionsetup[subfloat]{farskip=0pt}
                \subfloat[$K=2$]{%
                    \includegraphics[width=0.48\linewidth, height=.45\textwidth]{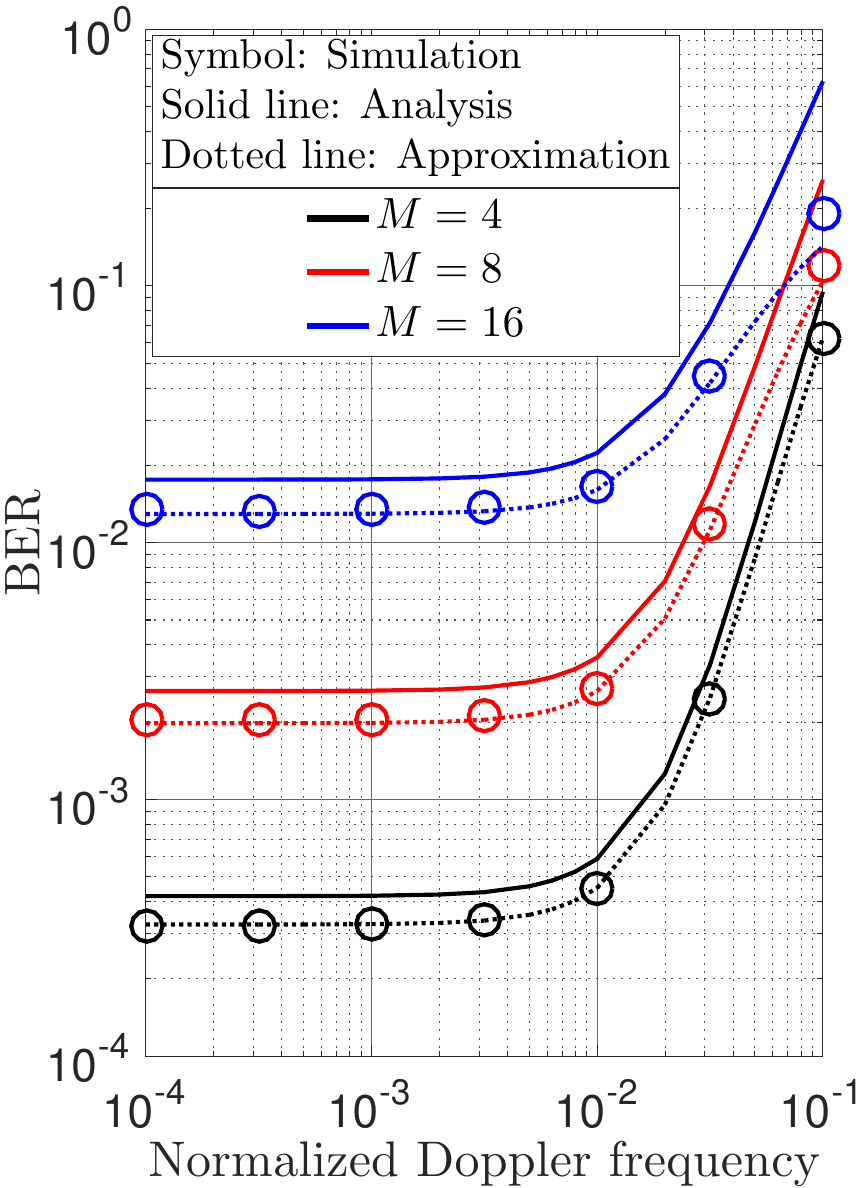}%
                    \label{fig:doppler-k2}}
                \hfill
                \subfloat[$K=4$]{%
                    \includegraphics[width=0.48\linewidth, height=.45\textwidth]{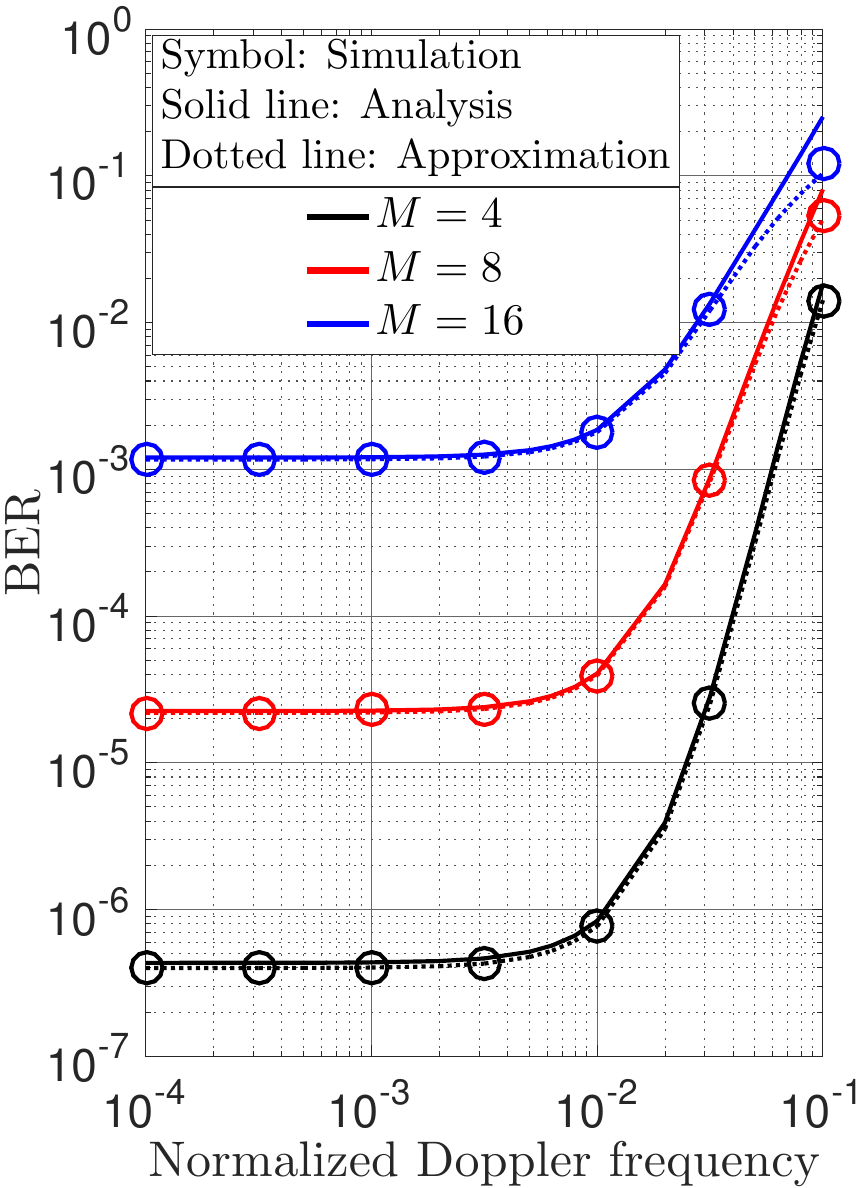}%
                    \label{fig:doppler-k4}}
                \caption{BER performance of Diff-STLC over normalized Doppler frequency at a fixed transmit SNR of $20\;{\rm dB}$.}
                \label{fig:doppler}
            \end{minipage}\hspace{0.025\textwidth}%
            \begin{minipage}[t]{0.30\textwidth}
                \vspace{0pt}
                \centering
                \includegraphics[width=\linewidth, height=.95\linewidth]{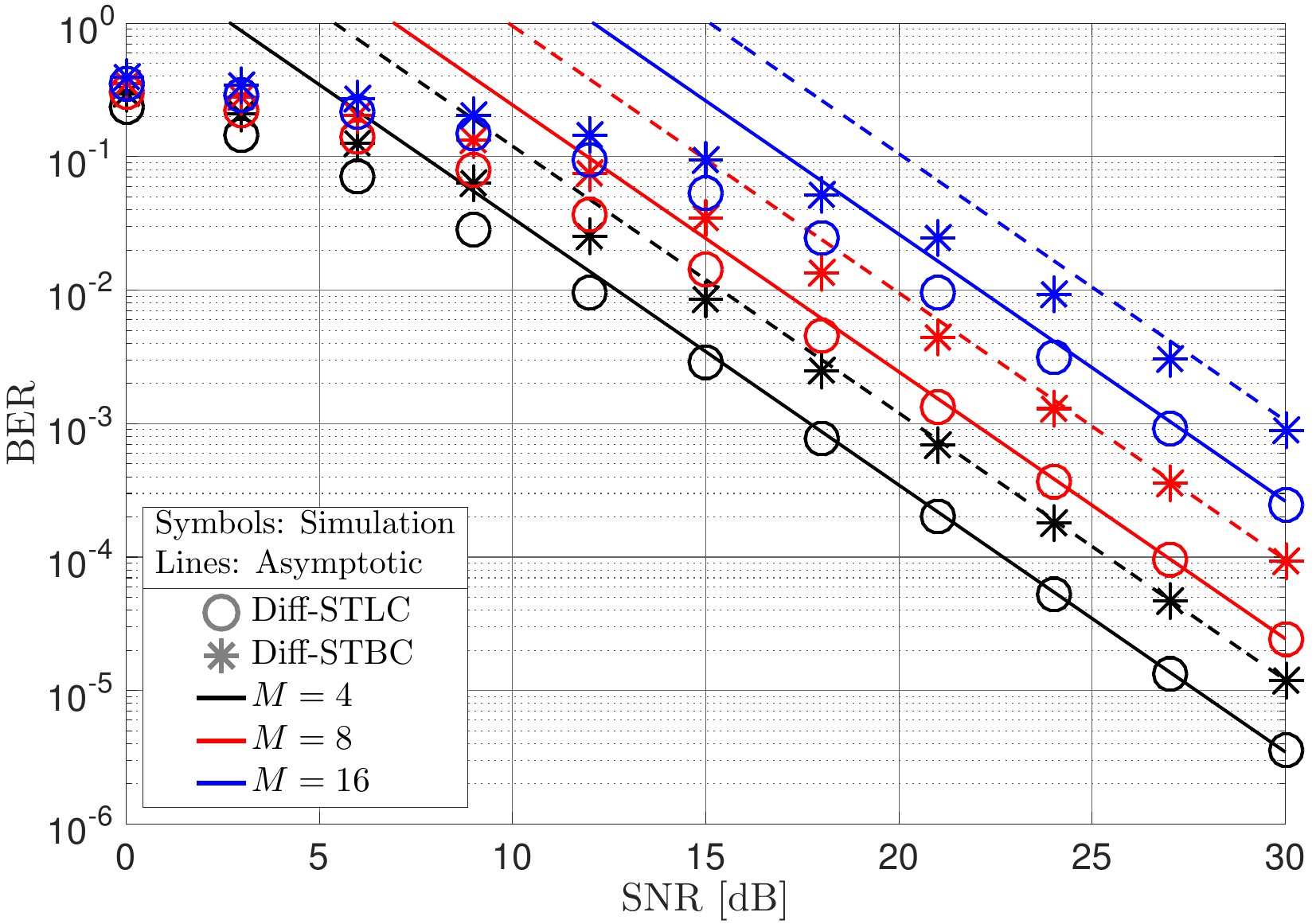}\par\vspace{-3pt}
                \caption{\red{BER comparison of $1\times2$ Diff-STLC, $2\times1$ Diff-STBC, and coherent schemes over transmit SNR for $f_dT_s=0$.}}
                \label{fig:asymptotic}
            \end{minipage}%
        }
        \vspace{-15px}
    \end{figure*}

    For each $(M,K,\rho,\gamma)$, the analytical curves are deterministically evaluated by forming $\boldsymbol{\Sigma}_a$ in \eqref{eq:Sigma-a}, computing $P_{a,b}(\bar{\mathbf{s}})$ from the QF inversion formula in \eqref{eq:qf-pep} through its equivalent finite-sum representation and averaging the resulting conditional PEPs over the stationary transmit-state distribution. For $M=4$, the state average is evaluated as a finite weighted sum over the exact reachable transmit-state set. \red{For $M=8$ and $M=16$, since the reachable transmit-state set is infinite, finite exhaustive state enumeration is impossible. Hence,} the state average is \red{evaluated numerically using} deterministic two-dimensional projected-Haar quadrature. The normalized state is parameterized as $\bar{\mathbf{s}}=\sqrt{2}e^{j\alpha}[\sqrt{u},\sqrt{1-u}e^{j\theta}]$, where $u\in[0,1]$, $\theta\in[0,2\pi)$, and the global phase $\alpha$ cancels from $\mathbf t_a\mathbf t_a^{\rm H}$. \red{The stationary distribution $\mu_M$ induces the projected measure $du\,d\theta/(2\pi)$,\footnote{\red{For $M$-PSK symbols with $M=2^m>4$ and integer $m$, the closure of the group generated by the encoder matrices in \eqref{eq:Cx} is the special unitary group $\mathrm{SU}(2)$. The normalized Haar measure on this group induces the uniform stationary distribution on $\mathcal O_M=\{\bar{\mathbf s}\in\mathbb C^{1\times2}:\|\bar{\mathbf s}\|^2=2\}$.}} and the state average is evaluated using a $p\times q$ tensor-product Gauss--Legendre rule, where $p$ and $q$ denote the numbers of quadrature points in the state coordinates $u$ and $\theta/(2\pi)$, respectively.} \red{Based on the grid-refinement results, we set $p=16$ and $q=32$.\footnote{\red{Refinement to $p=24$ and $q=48$ gave a maximum relative difference on the order of $10^{-9}$ over all points used to generate the analytical curves for $M=8$ and $M=16$ in Figs.~\ref{fig:snr} and~\ref{fig:doppler}.}}}

    \red{On the other hand, the PEP evaluation complexities of \eqref{eq:compact-mpsk-bound} and \eqref{eq:nn-approx} are $O(pqM^2(M-1)K^2)$ and $O(pqM^2K^2)$, respectively. Specifically, \eqref{eq:compact-mpsk-bound} considers $M-1$ wrong symbols at each of the two symbol positions, whereas \eqref{eq:nn-approx} retains two nearest neighbors per symbol. With $M^2$ transmitted symbol pairs and $pq$ quadrature points, the corresponding sums contain $2pqM^2(M-1)$ and $4pqM^2$ conditional PEP terms, respectively. Each conditional PEP requires $4K^2$ recursive updates after solving a fixed $4\times4$ Hermitian eigenvalue problem. Thus, for a fixed quadrature rule, these costs grow cubically with $M$ for \eqref{eq:compact-mpsk-bound} and quadratically for \eqref{eq:nn-approx}, while both grow quadratically with $K$.}

    \red{Fig. \ref{fig:snr} shows the BER performance versus the transmit SNR for two fixed normalized Doppler frequencies $f_dT_s\in\{0.01,0.05\}$.} We observe that the analytical expressions closely match the Monte Carlo results across all considered modulation orders and receive-antenna configurations. In particular, the BER union bound becomes tighter as the number of receive antennas $K$ increases, and the approximate BER expression captures the Monte Carlo trend in the medium-to-high SNR regime, where minimum-distance error events dominate. \red{Furthermore, as the SNR increases, the BER approaches a Doppler-induced error floor, and both analytical expressions capture this behavior.}

    Fig. \ref{fig:doppler} presents the BER versus normalized Doppler frequency at a fixed transmit SNR of $20\;{\rm dB}$. The BER union bound captures the overall Doppler-dependent trend of Diff-STLC, and the approximate expression closely follows the Monte Carlo curves in the low-to-moderate Doppler regime. \red{In particular, for $f_dT_s$ up to $10^{-1.5}\approx 0.032$, the maximum ratio of the union bound in \eqref{eq:compact-mpsk-bound} to the corresponding Monte Carlo results is approximately $1.12$ for $K=4$ and $1.61$ for $K=2$. Over the same range, \eqref{eq:nn-approx} differs from these results by less than $7\%$ across all configurations.} For larger Doppler frequencies, the union bound becomes \red{more} conservative because of the increasing overlap among pairwise error events, whereas the approximation may underestimate the BER by retaining only minimum-distance events.

    \section{Analytical Comparisons With Reciprocal STBC} \label{sec:asymp}
    The close agreement between the analytical expressions and Monte Carlo simulations supports using the approximate BER expression as an analytical basis for interpreting the BER behavior of Diff-STLC. In \cite[Remark 3]{TVT2024_DiffSTLC}, the BER advantage of Diff-STLC over Diff-STBC under symmetric reciprocal configurations was qualitatively attributed to the matrix-valued previous-block reference of the Diff-STLC detector. The following analysis provides a quantitative justification for the qualitative observation in \cite{TVT2024_DiffSTLC}. \red{To enable a closed-form comparison with the existing Diff-STBC analysis \cite{Gao2003_BERDiffSTBC}, we compare the quasi-static high-SNR coding gains, providing an analytical baseline for the observed performance gap. Numerical BER comparisons for nonzero Doppler frequencies are available in \cite[Figs.~3 and~4]{TVT2024_DiffSTLC}.} \red{Note that the reciprocal configurations use different radio-frequency (RF) resources: one transmit and $K$ receive chains for $1\times K$ Diff-STLC, and vice versa for $K\times1$ Diff-STBC. Structural duality has been exploited in their transceiver designs \cite{TVT2025_ReconfigurableDiffSTBCDiffSTLC}. The following comparison concerns link-level BER.}

    In the quasi-static high-SNR regime, i.e., $\gamma=1$ and $\rho\to\infty$, the approximate BER in \eqref{eq:nn-approx} admits the expansion
    \begin{equation}
        P_{{\rm b,L}}^{\rm approx}
        =
        C_{\rm L}(M,K)\rho^{-K}
        +
        o(\rho^{-K}),
    \end{equation}
    where $C_{\rm L}(M,K)$ denotes the high-SNR coding-gain coefficient determined by the modulation order $M$ and the number of receive antennas $K$, and $o(\rho^{-K})$ denotes terms that vanish faster than $\rho^{-K}$ as $\rho$ increases. This expansion shows that Diff-STLC achieves full diversity order $K$. Its high-SNR coding gain is governed by $C_{\rm L}(M,K)^{-1/K}$. The corresponding coding-gain coefficient is obtained from \eqref{eq:nn-approx} as
    \begin{equation}
        C_{\rm L}(M,K)
        =
        \frac{2}{\log_2 M}
        \frac{
            \mathbb E\!\left[
            \left(2Y_1+a_MY_2-a_MX\right)_+^K
            \right]}
        {\Gamma(K+1)d_M^K},
        \label{eq:cl-mk}
    \end{equation}
    where $(x)_+\!=\max\{x,0\}$, $d_M=4\sin^2(\pi/M)$ is the minimum squared Euclidean distance between adjacent $M$-PSK constellation points and $a_M=\sqrt{d_M/2}$. Also, $X$, $Y_1$, and $Y_2$ are independent Gamma random variables with shape parameter $K$ and unit scale, obtained after diagonalizing the pairwise metric-difference QF in \eqref{eq:q-ab} and summing over the $K$ receive branches in the quasi-static high-SNR limit.

    We first consider a case where $M=4$ and $K=2$. For comparison of reciprocal antenna configurations, the $1\times2$ Diff-STLC scheme is compared with its counterpart, the $2\times1$ Diff-STBC, which corresponds to the two-transmit antenna setup analyzed in \cite{Gao2003_BERDiffSTBC}; therefore, the quasi-static high-SNR expansion of the Diff-STBC QPSK BER expression can serve as a reference for Diff-STBC. Under the same total transmit-SNR normalization, \eqref{eq:cl-mk} gives $C_{\rm L}(4,2)=187/54\approx3.46$, while the leading coefficient obtained from \cite[(16)]{Gao2003_BERDiffSTBC} is $C_{\rm B}(4,2)=12$.

    \looseness=-1 Furthermore, although \cite{Gao2003_BERDiffSTBC} explicitly presents the BER expressions for BPSK and QPSK, its phase-statistic formulation is developed for $M$-PSK signaling and can be used to evaluate the corresponding high-SNR values for arbitrary $M$ in the same reciprocal Diff-STBC benchmark. Specifically, based on \cite[(9)--(11)]{Gao2003_BERDiffSTBC}, let $Z\sim\mathcal{CN}(0,1)$ and $W(u)=u+\sqrt{2u}Z$; then
    \begin{equation}
        C_{\rm B}(M,2)
        =
        4\int_0^\infty u\,\bar b_M(u)\,du,
        \label{eq:cb-mpsk-sector}
    \end{equation}
    where $\bar b_M(u)\!=\!\frac{1}{\log_2 M}\sum_{\ell=1}^{M-1}\bar d_M(\ell)\Pr\{\widehat\ell(W(u))=\ell\}$ is the conditional BER, with $\widehat\ell(W(u))$ denoting the detected phase offset of $W(u)$. The factor $4$ follows from the SNR conversion $\rho_{\rm B}=\rho/2$ between the per-symbol normalization of \cite{Gao2003_BERDiffSTBC} and the total transmit SNR normalization used in this paper, together with the second-order diversity of reciprocal Diff-STBC.

    For a coherent reference, under the same total transmit-SNR normalization, $2\times1$ STBC and $1\times2$ STLC achieve the same post-combining SNR $\rho G/2$, where $G=\|\mathbf h\|^2\sim\operatorname{Gamma}(2,1)$, and hence the same BER \cite{JSAC1998_Alamouti,ACCESS2018_STLC}. Because coherent detection avoids the previous-block noise term, $\bar b_M(u)$ in \eqref{eq:cb-mpsk-sector} is replaced by $\bar b_M(2u)$; averaging over $G$ yields the coherent high-SNR coefficient
    \begin{equation}
        C_{\rm C}(M,2)
        =4\int_0^\infty u\,\bar b_M(2u)\,du
        =\frac{C_{\rm B}(M,2)}{4},
        \label{eq:ccoh-mpsk}
    \end{equation}
    which corresponds to the conventional $3.01$-dB penalty of differential detection relative to coherent detection \cite{Ja01}.

    \looseness=-1 Table \ref{tab:coding-gain-k2} summarizes the quasi-static high-SNR coding-gain coefficients of Diff-STLC, the reciprocal Diff-STBC, and coherent benchmarks. \red{All schemes have the same unit average total transmit power, noise variance $\sigma_z^2$, and information rate of $\log_2 M$ bits per data channel use. For $N$ data blocks, both differential schemes require one two-slot initial reference block with the same energy as a data block \cite{TVT2025_ReconfigurableDiffSTBCDiffSTLC}, giving a rate of $\frac{N}{N+1}\log_2 M$ bits per channel use including the reference. For the coherent benchmarks, we assume perfect CSI without accounting for CSI-acquisition overhead.} All schemes achieve diversity order two. For the same asymptotic BER, Diff-STLC requires $10\log_{10}\sqrt{C_{\rm B}(M,2)/C_{\rm L}(M,2)}=\{2.70,2.96,3.02\}\;{\rm dB}$ less SNR than Diff-STBC for $M\in\{4,8,16\}$. Its SNR penalty relative to the coherent space-time codes is only $10\log_{10}\sqrt{C_{\rm L}(M,2)/C_{\rm C}(M,2)}=\{0.31,0.05,\approx\!0\}\;{\rm dB}$. Thus, Diff-STLC recovers nearly all of the conventional differential-detection loss and approaches the coherent benchmark at higher modulation orders. The unrounded 16-PSK difference, $-0.006\;{\rm dB}$, is reported as zero because $C_{\rm L}(16,2)$ is approximation-based and does not imply an actual advantage over coherent detection. \red{Furthermore, Fig.~\ref{fig:asymptotic} compares the asymptotic BER curves obtained using the coefficients in \eqref{eq:cl-mk}--\eqref{eq:ccoh-mpsk} with the Monte Carlo simulations. As the SNR increases, the Monte Carlo results approach the corresponding asymptotic curves, supporting the coding-gain comparison in Table~\ref{tab:coding-gain-k2}.}

    \begin{table}[!t]
        \caption{Analytical quasi-static high-SNR comparison of $1\times2$ Diff-STLC with $2\times1$ differential and coherent STBCs.}
        \label{tab:coding-gain-k2}
        \centering
        \begin{tabular}{c|c|c|c}
            \hline
            $M$ & $C_{\rm L}(M,2)$ & $C_{\rm B}(M,2)$ & $C_{\rm C}(M,2)$ \\
            \hline
            4  & $3.46$ & $12.00$ & $3.00$ \\
            8  & $24.42$ & $95.32$ & $23.83$ \\
            16 & $262.12$ & $1051.35$ & $262.84$ \\
            \hline
        \end{tabular}
        \vspace{-10px}
    \end{table}

    \balance
    \section{Conclusion}
    \looseness=-1 This paper presented an analytical BER framework for $M$-PSK Diff-STLC. We first established the decision-region equivalence between the bounded ML and JML receivers for PSK modulation. We then derived a BER union bound by expressing each conditional PEP as an indefinite Hermitian QF tail probability of the jointly Gaussian four-slot received vector and averaging it over the transmit-state distribution. We also derived an approximate BER expression that quantifies both the coding-gain advantage of Diff-STLC over reciprocal Diff-STBC and its performance gap to coherent STBC--or, equivalently, coherent STLC--in the quasi-static high-SNR regime. Since all schemes achieve the same diversity order, their asymptotic performance differences are governed entirely by coding gain. \red{In this regime, Diff-STLC outperforms reciprocal Diff-STBC in terms of link-level BER} and approaches the coherent benchmarks for the higher modulation orders.

    \setlength{\IEEEilabelindent}{0pt}
    \bibliographystyle{IEEEtran}
    \bibliography{IEEEabrv,Reference_clean}

\end{document}